\ifx\pdfoutput\undefined
  \PassOptionsToPackage{dvipdfm}{graphicx}
  \PassOptionsToPackage{dvipdfm}{xcolor}
  \PassOptionsToPackage{dvipdfm}{hyperref}
\else
  \ifnum\pdfoutput=0
    \PassOptionsToPackage{dvipdfm}{graphicx}
    \PassOptionsToPackage{dvipdfm}{xcolor}
    \PassOptionsToPackage{dvipdfm}{hyperref}
  \fi
\fi
\RequirePackage{fix-cm}
\documentclass{iopjournal}
\usepackage{amsmath,amssymb}
\ifx\pdfoutput\undefined
  \newcommand{\TeGraphic}[2]{\includegraphics[#1]{#2.eps}}
\else
  \ifnum\pdfoutput=0
    \newcommand{\TeGraphic}[2]{\includegraphics[#1]{#2.eps}}
  \else
    \newcommand{\TeGraphic}[2]{\includegraphics[#1]{#2.pdf}}
  \fi
\fi
\hypersetup{colorlinks=false,pdfborder={0 0 0},
  pdftitle={B(E2;6+1 -> 4+1) anomaly in 124,126Te},
  pdfauthor={Suo-chang Jin, Tie Wang and Tao Wang}}

\fancyhfoffset[L]{0pt}
\renewcommand{\articletype}[1]{%
  {\noindent\Large\sffamily Physica Scripta\par}
  \vspace{5mm}{\noindent\small\sffamily\bfseries\MakeUppercase{#1}\par}\vspace{4mm}}
\begin{document}
\articletype{Paper}

\title{$B(E2;6^+_1\rightarrow4^+_1)$ anomaly in $^{124,126}$Te}

\author{Suo-chang Jin$^{1,*}$, Tie Wang$^{1,\dagger}$ and Tao Wang$^{2,\sharp}$}\par
\affil{$^1$Department of Physics, College of Science, Yanbian University, Yanji, 133002, People's Republic of China}\par
\affil{$^2$College of Physics and Engineering Technology, Tonghua Normal University, Tonghua 134000, People's Republic of China}\par
\email{$^*$18243725176@163.com;$^\dagger$twang@ybu.edu.cn;$^{\sharp}$suiyueqiaoqiao@163.com}\par
\par

\begin{abstract}
$B(E2;6^+_1\rightarrow4^+_1)$ anomaly in $^{124,126}$Te is studied in the interacting boson model with SU(3) higher-order interactions (SU3-IBM). Appropriate parameters are selected to describe the reduced transition strengths while keeping the relative level positions and the overall shapes of the calculated level schemes similar to the experimental data. The main experimental level structure is reproduced in both nuclei, with a better correspondence for $^{124}$Te. The anomalous $B(E2;6^+_1\rightarrow 4^+_1)$ strength is particularly well described in $^{126}$Te. These results show that the SU(3) higher-order interactions can describe the $B(E2;6^+_1\rightarrow4^+_1)$ anomaly together with the main experimental level structure. The implications of the fits and the further constraints from the electric quadrupole moments are discussed.
\end{abstract}

\section{Introduction}

The interacting boson model (IBM) describes the collective states of even-even nuclei with the U(6) symmetry in terms of correlated valence-nucleon pairs represented by $s$ or $d$ bosons with angular momentum $L=0$ or $L=2$ \cite{Iachello75,Iachello87}. Its four U(5), SU(3), O(6) and $\overline{\textrm{SU(3)}}$ dynamical symmetry limits provide descriptions of spherical vibration, prolate rotation, $\gamma$-soft rotation and oblate rotation, respectively. Thus this algebraic model is very suitable for describing various shape phase transitions in nuclei \cite{Casten06,Casten07,Casten10,Fortunato21,Jolie01,Jolie03,Iachello04,Wang08}.

In the U(5) symmetry limit for the description of spherical vibration, the two-phonon excitation contains three states with $L=4,2,0$, and the three-phonon excitation contains five states with $L=6,4,3,2,0$. Energy level structures that look very similar to these features with approximately equal distances in the Cd (Z=48) and Te (Z=52) isotopes have therefore often been associated with spherical vibrational motion. The Cd puzzle that the spherical excitation may not exist arose when the electromagnetic transitional properties were examined together with the excitation energies \cite{Garrett08,Garrett12,Batchelder12,Garrett19,Garrett20}. The resemblance to the phonon spectrum does not imply the existence of the spherical shape, which was examined in detail from the Sr to the Te nuclei \cite{Heyde16,Garrett18}.

SU(3) symmetry has long played an important role in nuclear structure \cite{Kota20}. Recently, Wang introduced an extended IBM with SU(3) higher-order interactions \cite{Wang26} and proposed a new spherical-like $\gamma$-soft spectrum to resolve the Cd puzzle \cite{Wang22}. The competition between the SU(3) second- and third-order Casimir operators produces low-lying groups resembling those of a spherical vibrator, while the E2 transitions have the $\gamma$-soft features. Subsequent studies of the normal states in $^{108-120}$Cd, and $^{104,106,108}$Pd, and the new shape phase transition within them extended this description to realistic nuclei \cite{Wang251,Wang252,Zhao26}. The new model has also been used to successfully describe the prolate-oblate asymmetric shape transition \cite{Fortunato11,Zhang12,Wang23,Teng25}, the small triaxial deformation of the large-deformed nuclei $^{154}$Sm and $^{166}$Er \cite{Zhou261,Zhou262}, the O(6)-like $\gamma$-softness in $^{196}$Pt \cite{Wang24} and the E(5)-like spectrum in $^{82}$Kr \cite{Zhou23}.

Over the past decade, a new hot topic in the field of nuclear structure has been the B(E2) anomaly \cite{Os168,W166,Pt172,Os170}. In the conventional collective model, the electromagnetic transition strength from the $4_{1}^{+}$ state to the $2_{1}^{+}$ state is larger than the one from the $2_{1}^{+}$ state to the $0_{1}^{+}$ state, that is $B_{4/2}=B(E2;4_{1}^{+}\rightarrow 2_{1}^{+})/B(E2;2_{1}^{+}\rightarrow 0_{1}^{+})>1$. However, experimental evidence has revealed counterexamples with $B_{4/2}<1$, necessitating a new understanding of the collective excitations in atomic nuclei. In the SU3-IBM, this special anomalous phenomenon can be explained by introducing the SU(3) higher-order interactions and the triaxiality \cite{Zhang14,Wang20,Zhang22,Wang231,Zhang24,Pan24,Teng251,Zhang252,Cheng25,Teng255,Zhang26,Wang261}. Moreover, previous proton-neutron IBM-2 can also explain this phenomenon \cite{Teng254,Teng253,Teng26}. However, none of these explanations seems entirely complete for they do not provide a particularly natural explanation for all the experimental phenomena associated with the B(E2) anomaly \cite{Qi26,Pascu261,Pascu262,Budaca26}.

The Te isotopes ($Z=52$) lie just above the $Z=50$ shell closure and have low-lying spectra with a nearly vibrational appearance. However, the E2 transitions of the heavier isotopes do not follow the simple vibrational relations. The recent Coulomb-excitation study of $^{124}$Te found the $6^+_1\rightarrow4^+_1$ transition strength below those of the lower transitions and well below the spherical-vibrator expectation \cite{Te124}. A similar reduction is also present in $^{126}$Te \cite{Te126}. Recent IBM calculations for the Te isotopes also show that higher-order interactions can affect the anomalous E2 ratios while a vibrational contribution remains important in the low-energy spectrum \cite{Te}. In this paper, we apply the SU3-IBM to $^{124,126}$Te with the new spherical-like $\gamma$-softness as the starting point for discussion. We emphasize the relative positions within the bands and the overall shapes of the level schemes. The purpose is to describe the $B(E2;6^+_1\rightarrow4^+_1)$ anomaly while keeping these features similar to the experimental data. We first discuss $^{124}$Te and then $^{126}$Te. The fitting results are considered together in the discussion, where the higher levels and the electric quadrupole moments are also examined.

\section{$B(E2;6^+_1\rightarrow4^+_1)$ anomaly}

\begin{figure}[htbp]
\centering
\TeGraphic{width=.62\textwidth}{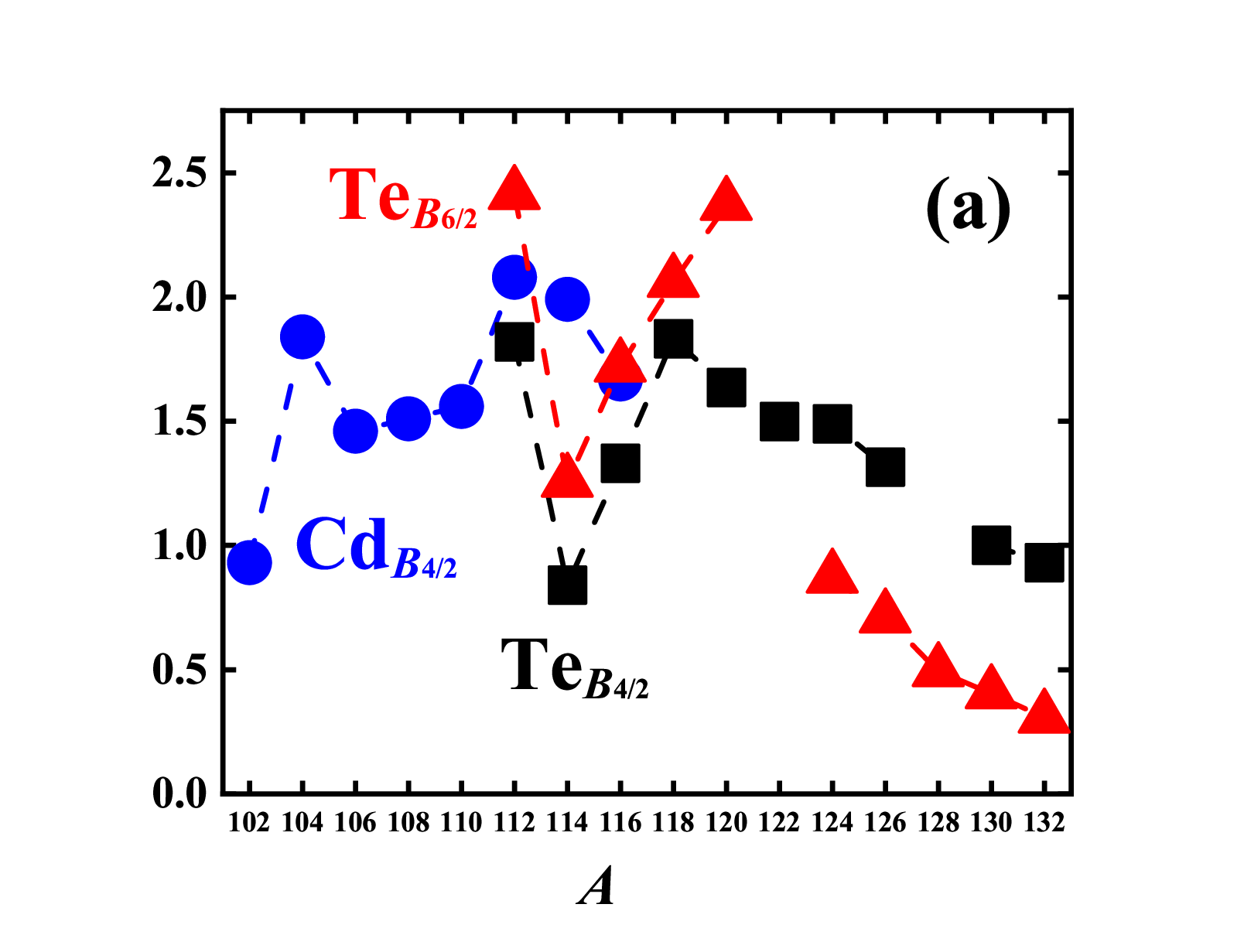}
\TeGraphic{width=.62\textwidth}{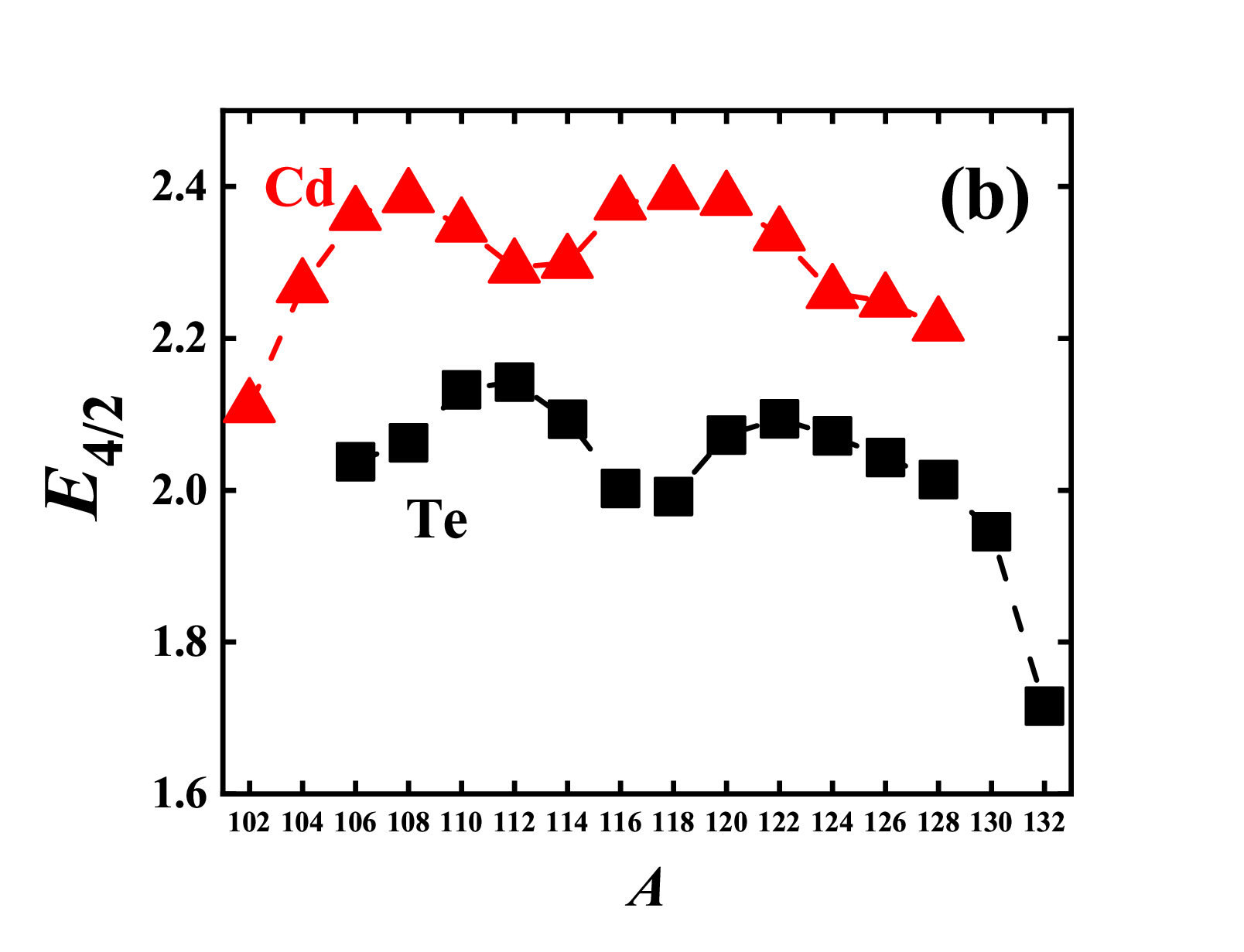}
\TeGraphic{width=.62\textwidth}{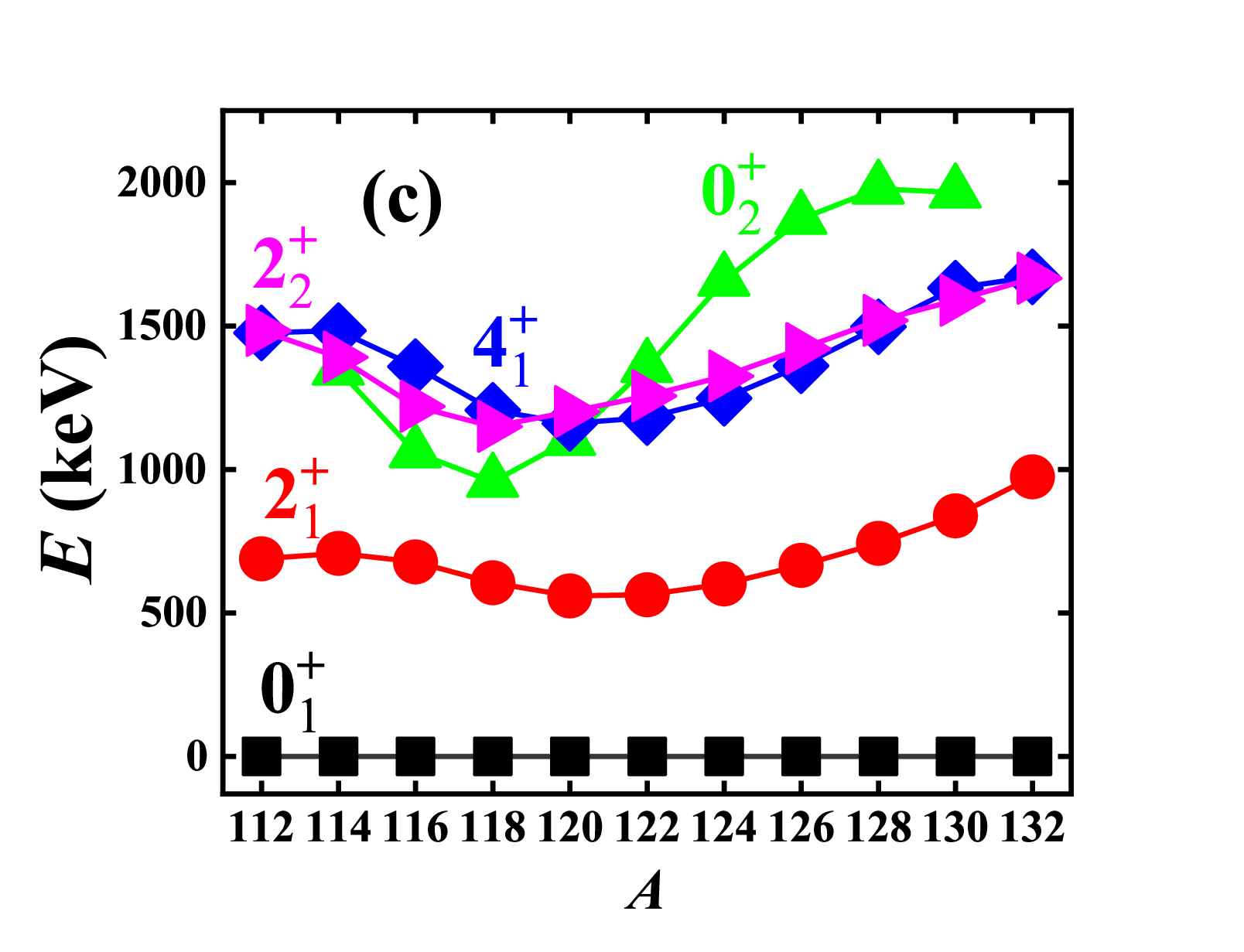}
\caption{(a) Evolution of $B_{4/2}$ (black squares) and $B_{6/2}$ (red triangles) for Te isotopes \cite{Te124,Te126,Doncel17,Te114,Pascu25,Cederlof23,Pasternak02,Saxena14,Elekes15,Coombes22,Hicks22,Mayr26}, and of $B_{4/2}$ (blue circles) for Cd isotopes \cite{Garrett20,Wang251,Siciliano21}. (b) Evolution of $E_{4/2}$ for Te isotopes (black squares) and Cd isotopes (red triangles) from ENSDF \cite{ENSDF}. (c) Evolution of the $0_1^+$, $2_1^+$, $4_1^+$, $2_2^+$ and $0_2^+$ energies for Te isotopes \cite{ENSDF,VonSpee24}.}
\label{fig:1}
\end{figure}

It can be found that the evolutional behaviors of the Te isotopes are much more complicated than the ones of the Cd and Pd isotopes \cite{Wang251,Wang252}, see \ref{fig:1} (a-c), which presents new challenges to the SU3-IBM and provides case studies supporting the validity of this theory.

We use the ratio $B_{6/2}=B(E2;6^+_1\rightarrow4^+_1)/B(E2;2^+_1\rightarrow0^+_1)$ to characterize this anomaly. Fig. \ref{fig:1} (a) shows the experimental systematics of the $B_{4/2}$ and $B_{6/2}$ values for the Te isotopes and of the $B_{4/2}$ values for the Cd isotopes. The $B_{4/2}$ anomaly has been the main topic in the past decade, and $^{114}$Te has been found to have this anomaly \cite{Te114}. Fig. \ref{fig:1} (a) shows that this $B_{4/2}$ anomaly is really a phenomenon that occurs very suddenly for $A=114$, and the two adjacent nuclei $^{112}$Te and $^{116}$Te are normal. Despite the many explanations offered, this sudden appearance still seems quite unusual. For the lighter Te nuclei, the $B_{6/2}$ value, which is larger than the $B_{4/2}$ value, remains the smallest at $^{114}$Te as well. Higher-order interactions in the IBM can account for the occurrence of $B_{4/2}<1$ in $^{114}$Te. Quantitative agreement with the measured ratio remains to be established \cite{Te}. For the heavier Te nuclei, the $B_{4/2}$ values decrease when $A\geq 118$ and for $^{124,126}$Te, they are normal. However, for $A\geq 124$, the $B_{6/2}$ values are smaller than the $B_{4/2}$ values, and also smaller than 1.0. This is the $B(E2;6^+_1\rightarrow4^+_1)$ anomaly discussed in this paper. For a spherical vibrator, the $2^+_1$, $4^+_1$, and $6^+_1$ states are associated with successive phonon excitations. The E2 strengths increase along the sequence, giving $B_{6/2}=3.0$ in the harmonic-vibrator model \cite{Te124}. The measured strengths in the heavier Te isotopes behave differently. The $6^+_1\rightarrow4^+_1$ transition strength becomes weaker than the $2^+_1\rightarrow0^+_1$ one, although the energy sequence still resembles a vibrational one. The anomaly thus concerns the relation between the level structure and the E2 transition strengths.

In general considerations of the previous nuclear structure, the evolutional behavior of the $B_{4/2}$ and $B_{6/2}$ values with the increase of the neutron number reaches a maximum at the spherical phonon excitation and then decreases for the emergence of the deformation. Fig. \ref{fig:1} (a) shows that this is not so simple for the evolutional behavior of the $B_{4/2}$ value of the Cd isotopes, which were regarded as the typical spherical shape. From $A=102$ to 116 (the maximum boson number of the Cd isotopes), this $B_{4/2}$ value increases firstly, then decreases, then increases again, and finally decreases once more, which demonstrates a complex collective effect, and can not be explained by previous simple understanding. Of course, the Te isotopes exhibit more complex evolutional behaviors.

$E_{4/2}=E_{4_{1}^{+}}/E_{2_{1}^{+}}$ is an effective signal for the emergence of collectivity in nuclei. In general considerations, this value increases with the increase of the neutron number, which is the most robust feature of collectivity \cite{Casten10}. Fig. \ref{fig:1} (b) shows the evolutional behavior of the $E_{4/2}$ values of the Te isotopes and of the Cd isotopes. They show similar behaviors, increasing first and then decreasing, which is very different from the simple consideration. For the Cd isotopes, this value is nearly larger than 2.2, which implies better collectivity. For the Te isotopes, this value seems smaller, which is very interesting. It is found that it has a small value of 2.0 for lighter Te nuclei, which is a feature of the spherical phonon excitation, but for even lighter nuclei, this value is larger than 2.0, so this is in fact a signal for the new spherical-like $\gamma$-softness \cite{Wang251}. For $^{124,126}$Te, this value is larger than 2.0, so the $B(E2;6^+_1\rightarrow4^+_1)$ anomaly is also a collective phenomenon, which is different from the one in $^{132}$Te. For the similarity of the evolutional behaviors of the $E_{4/2}$ values of the Te and Cd isotopes, the same primary collective mechanisms govern them, which has been discussed in \cite{Zhao26}.

Fig. \ref{fig:1} (c) shows the evolutional behaviors of the  $2_{1}^{+}$, $4_{1}^{+}$, $2_{2}^{+}$ and $0_{2}^{+}$ states of the Te isotopes. For the lighter Te nuclei, the $4_{1}^{+}$, $2_{2}^{+}$ and $0_{2}^{+}$ states are nearly degenerate, and this seems to be a signal for spherical vibration. However, as seen in \cite{Wang251,Wang252}, it is in fact a feature for this new spherical-like $\gamma$-softness. For heavier Te nuclei, the $0_{2}^{+}$ state is much higher than the $4_{1}^{+}$, $2_{2}^{+}$ states, and this seems a signal for the O(6) $\gamma$-softness. However, this O(6)-like $\gamma$-softness can be also explained by the SU3-IBM \cite{Wang24}.

These experimental results indicate that the collective evolution of atomic nuclei is not particularly universal; rather, it is highly sensitive to specific numbers of protons and neutrons. It is reasonable to assume that, if more experimental data are taken into account, this sensitivity will become even more pronounced. In the IBM's previous simple understanding, this sensitivity does not exist; however, in the SU3-IBM, it can be understood. This requires many fitting works; here, we focus on the $B(E2;6^+_1\rightarrow4^+_1)$ anomaly in $^{124,126}$Te as a potential breakthrough point for solving these problems.

\begin{table}[htbp]
\caption{Fitted parameters for $^{124,126}$Te.}
\label{tab:2}
\centering
\small
\renewcommand{\arraystretch}{1.17}
\begin{tabular}{lcc}
\hline
  & $^{124}$Te & $^{126}$Te\\
\hline
$c$ (keV) & 1039.20 & 1365.45\\
$\eta$ & 0.50 & 0.50\\
$\alpha$ & 0.80 & 0.38\\
$\beta$ & 0.498 & 0.366\\
$\gamma$ & 4.00 & 1.72\\
$\delta$ & 1.75 & 2.57\\
$\rho$ (keV) & $-0.081$ & $-0.0104$\\
$e$ ($(\mathrm{W.u.})^{1/2}$) & 2.755 & 2.645\\
\hline
\end{tabular}
\end{table}

\section{Hamiltonian}

The SU3-IBM Hamiltonian is as follows \cite{Wang251,Wang252}
\begin{equation}
\begin{split}
\hat H={}&c\Biggl[(1-\eta)\hat n_d+\eta\Biggl(-\frac{\hat C_2[SU(3)]}{2N}
+\alpha\frac{\hat C_3[SU(3)]}{2N^2}\\
&+\beta\frac{\hat C_2^2[SU(3)]}{2N^3}
+\gamma\frac{\hat\Omega}{2N^2}
+\delta\frac{\hat\Lambda}{2N^3}\Biggr)\Biggr]
+\rho\hat L\cdot\hat L,
\end{split}
\label{eq:h}
\end{equation}
where $N$ is the total boson number; $c$ and $\rho$ are in keV, and $\eta$, $\alpha$, $\beta$, $\gamma$, and $\delta$ are dimensionless. The boson numbers are $N=6$ for $^{124}$Te and $N=5$ for $^{126}$Te. The operators entering the Hamiltonian are
\begin{align}
\hat n_d&=d^\dagger\cdot\tilde d,\label{eq:nd}\\
\hat Q&=[d^\dagger\times\tilde s+s^\dagger\times\tilde d]^{(2)}
-\frac{\sqrt7}{2}[d^\dagger\times\tilde d]^{(2)},\label{eq:q}\\
\hat L&=\sqrt{10}[d^\dagger\times\tilde d]^{(1)},\label{eq:l}\\
\hat\Omega&=[\hat L\times\hat Q\times\hat L]^{(0)},\label{eq:omega}\\
\hat\Lambda&=[(\hat L\times\hat Q)^{(1)}
\times(\hat L\times\hat Q)^{(1)}]^{(0)}.\label{eq:lambda}
\end{align}
The SU(3) second- and third-order Casimir operators can be written as
\begin{align}
\hat C_2[SU(3)]&=2\hat Q\cdot\hat Q+\frac{3}{4}\hat L\cdot\hat L,\label{eq:c2}\\
\hat C_3[SU(3)]&=-\frac{4\sqrt{35}}{9}
[\hat Q\times\hat Q\times\hat Q]^{(0)}
-\frac{\sqrt{15}}{2}\hat\Omega.\label{eq:c3}
\end{align}
For the SU(3) irreducible representation $(\lambda,\mu)$, the corresponding eigenvalues are
\begin{align}
C_2(\lambda,\mu)&=\lambda^2+\mu^2+\lambda\mu+3\lambda+3\mu,\label{eq:c2eig}\\
C_3(\lambda,\mu)&=\frac{1}{9}(\lambda-\mu)(2\lambda+\mu+3)
(\lambda+2\mu+3).\label{eq:c3eig}
\end{align}

The E2 transition operator is
\begin{equation}
\hat T(E2)=e\hat Q,
\label{eq:e2}
\end{equation}
where $e$ is the positive boson effective charge. The same quadrupole operator is used for the E2 transitions and the static quadrupole moments. For each nucleus, $e$ is fixed by the $B(E2;2^+_1\rightarrow0^+_1)$ transition strength. All other transition strengths are calculated with this charge and the eigenstates of the fitted Hamiltonian. The Hamiltonian is diagonalized for a fixed boson number $N$ and angular momentum $L$.

The fitted parameters are listed in Table~\ref{tab:2}. Both nuclei have $\eta=0.50$, while the coefficients of the SU(3) interactions and the rotational term are different. The effective charges $e$ are determined from the experimental $2^+_1\rightarrow0^+_1$ $B(E2)$ values respectively.

\section{Results for $^{124}$Te}

\begin{figure}[htbp]
\centering
\begin{minipage}[b]{.62\textwidth}
\centering
\TeGraphic{width=\textwidth}{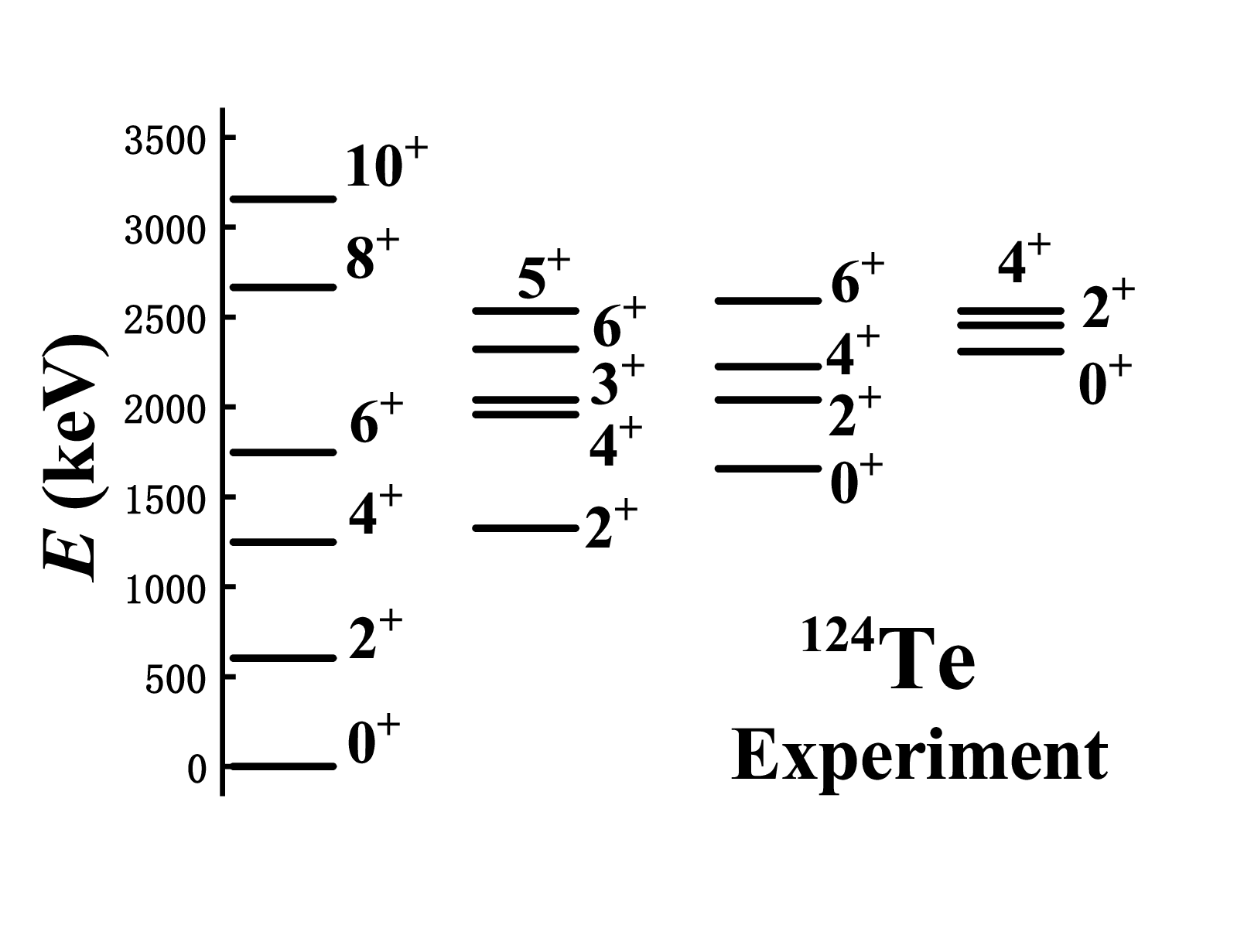}\\[-1mm]
\end{minipage}\hfill
\begin{minipage}[b]{.62\textwidth}
\centering
\TeGraphic{width=\textwidth}{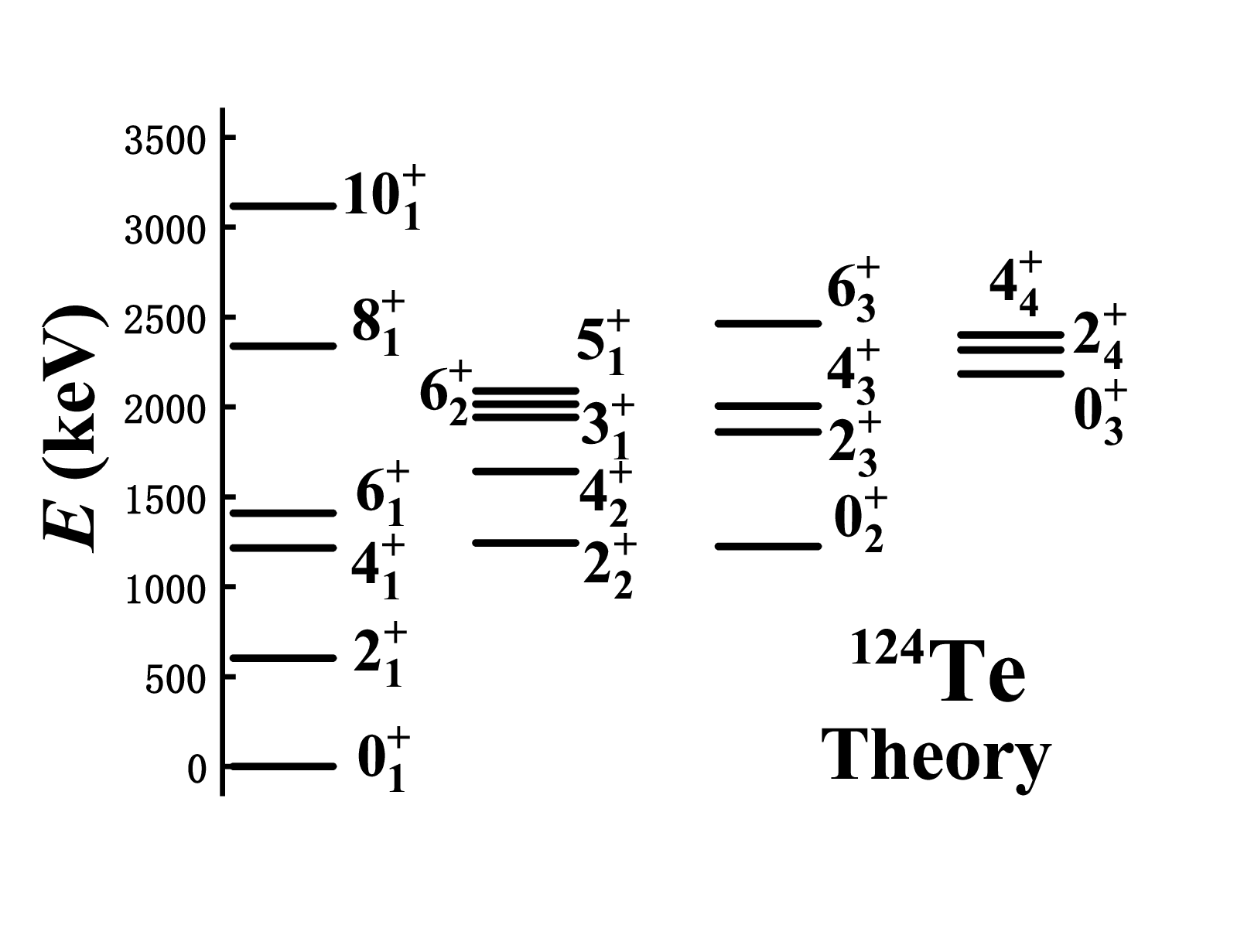}\\[-1mm]
\end{minipage}
\caption{Experimental (top) and calculated (bottom) level schemes of $^{124}$Te. Experimental data follow Ref. \cite{2008Katakura}.}
\label{fig:te124}
\end{figure}

 We begin with the experimental and calculated level schemes of $^{124}$Te in Fig. \ref{fig:te124}. The sequence of $0^+_1$, $2^+_1$, $4^+_1$, $6^+_1$, $8^+_1$, and $10^+_1$ states increases regularly with angular momentum in both panels. The other displayed states form related groups alongside this sequence. In particular, the calculated $2^+_2$, $4^+_2$, $3^+_1$, $6^+_2$, and $5^+_1$ levels in the $\gamma$-band retain the main order found experimentally. Their relative positions give a similar outline extending from the lower states to the higher group.

The $0^+_2$, $2^+_3$, $4^+_3$, and $6^+_3$ states provide another comparison of the band shape. The higher group containing the $0^+_3$, $2^+_4$, and $4^+_4$ levels continues the organization of the lower levels. These comparisons involve states with different angular momenta and several excited $0^+$ levels. The agreement in their main level arrangement is therefore more informative than the reproduction of a single energy ratio.

Two relative positions are especially clear in the comparison: the $4^+_2$ level is below the $3^+_1$ level, and the $6^+_2$ level is below the $5^+_1$ level. Both are retained by the calculation. These relations are part of the common band outline and should be examined together with the positions of the excited $0^+$ states. They give a more specific comparison than the observation that the lowest even-spin levels rise in energy. In particular, the relative placement of the even- and odd-spin members is obtained with the parameters used for the anomalous E2 transition.

\begin{table}[htbp]
\caption{Experimental and calculated $B(E2)$ values for $^{124}$Te in W.u.}
\label{tab:e2te124}
\centering
\small
\renewcommand{\arraystretch}{1.17}
\begin{tabular*}{0.94\textwidth}{@{\extracolsep{\fill}}lccccc@{}}
\hline
Transition              & Experiment I        & Experiment II                             & GCM       & $E(5)$        & Theory\\
\hline
$2^+_1\rightarrow0^+_1$ & $30.9(3)$           & $31.1(5)$                                 & 30.7      & 31.1              & 30.9\\
$4^+_1\rightarrow2^+_1$ & $33(4),\ 46(5)$     & $35.9(17)$                                & 55.7      & 49.0              & 40.0\\
$6^+_1\rightarrow4^+_1$ & $27(9)$             &  --                                       & 74.9      & 60.3              & 16.7\\
$2^+_2\rightarrow2^+_1$ & $53(7),\ 42(6)$     & $22.1^{+4.5}_{-4.3},\ 55.5^{+10.9}_{-9.9}$ & 37.0      & 49.0              & 47.5\\
$2^+_2\rightarrow0^+_1$ & $0.38(5),\ 0.6(1)$  & $0.83^{+0.23}_{-0.16}$                    & 0.0009    & 0.9               & 0.31\\
$0^+_2\rightarrow2^+_1$ & $11(6)$             & $14.3(29)$                                & 41.9      & 15.2              & 25.2\\
$4^+_2\rightarrow4^+_1$ & $22^{+24}_{-13}$    & $14.1^{+3.0}_{-2.8}$                      & 23.0      & 18.2              & 37.6\\
$3^+_1\rightarrow2^+_2$ &          --         & $59^{+10}_{-10}$                          & --        & 43.0              & 31.1\\
$4^+_2\rightarrow2^+_1$ &          --         & $4.3(9)$                                  & --        & 0                 & 2.45\\
$4^+_2\rightarrow2^+_2$ &          --         & $12.7^{+7.4}_{-5.8}$                      & --        & 31.7              & 26.6\\
\hline
\end{tabular*}
\par\smallskip
\begin{minipage}{0.94\textwidth}
\footnotesize Experiment I and the GCM fit are from Ref.~\cite{Te124}. Experiment II and the $E(5)$ results are from Ref.~\cite{2017Hicks}.
\end{minipage}
\end{table}

The important E2 result is obtained within this level structure. As shown in Table~\ref{tab:e2te124}, the $4^+_1\rightarrow2^+_1$ transition strength remains larger than the $2^+_1\rightarrow0^+_1$ B(E2) value, whereas the $6^+_1\rightarrow4^+_1$ value is reduced below both. Thus the calculation preserves strong  $4^+_1\rightarrow2^+_1$ transitions while reducing the $6^+_1\rightarrow4^+_1$ transition strength.

The transitions from the $2^+_2$ state also show a clear difference in strength. The decay to the $2^+_1$ state remains strong, while the direct transition to the $0^+_1$ state is weak. The calculation gives this relation as well as the anomalous $6^+_1\rightarrow4^+_1$ transition strength. The reduction is consequently not common to all the calculated E2 transitions. It occurs together with many transitions among the lower states.

For $^{124}$Te, the low-lying energies and quadrupole observables were used to constrain the general collective model (GCM) of Reece \textit{et al.} \cite{Te124}. The $6^+_1\rightarrow4^+_1$ transition strength is overestimated by both the fitted GCM and the $E(5)$ calculation of Hicks \textit{et al.} \cite{2017Hicks}, while the suppression is reproduced by the present fit with a residual underestimate (Table~\ref{tab:e2te124}). The finite $2^+_2\rightarrow0^+_1$ strength is also better reproduced by the present fit than by the GCM, in which this branch is nearly extinguished. In the $E(5)$ comparison the E2 scale was set by the $2^+_1\rightarrow0^+_1$ decay, but the $O(5)$ selection rule forbids the observed $4^+_2\rightarrow2^+_1$ branch \cite{2017Hicks}. These two branches test the structure of the excited states beyond the normalization of the yrast strengths.

A similar underestimate of the $6^+_1\rightarrow4^+_1$ strength was found in the single-configuration SU3-IBM calculation for $^{114}$Cd, where the omission of mixing between normal and intruder configurations was identified as a possible source of discrepancies \cite{Wang251}. The parallel with $^{124}$Te supports applying the same framework to both chains and motivates a test of configuration mixing in Te.

The $^{124}$Te comparison thus connects the band shapes, the reduced $6^+_1\rightarrow4^+_1$ transition strength, and the relative strengths of the transitions from the $2^+_2$ state. These observables are obtained from one set of Hamiltonian parameters. Their joint description is the main result for this nucleus and provides the starting point for the neighboring $^{126}$Te calculation.

\section{Results for $^{126}$Te}

\begin{figure}[htbp]
\centering
\begin{minipage}[b]{.62\textwidth}
\centering
\TeGraphic{width=\textwidth}{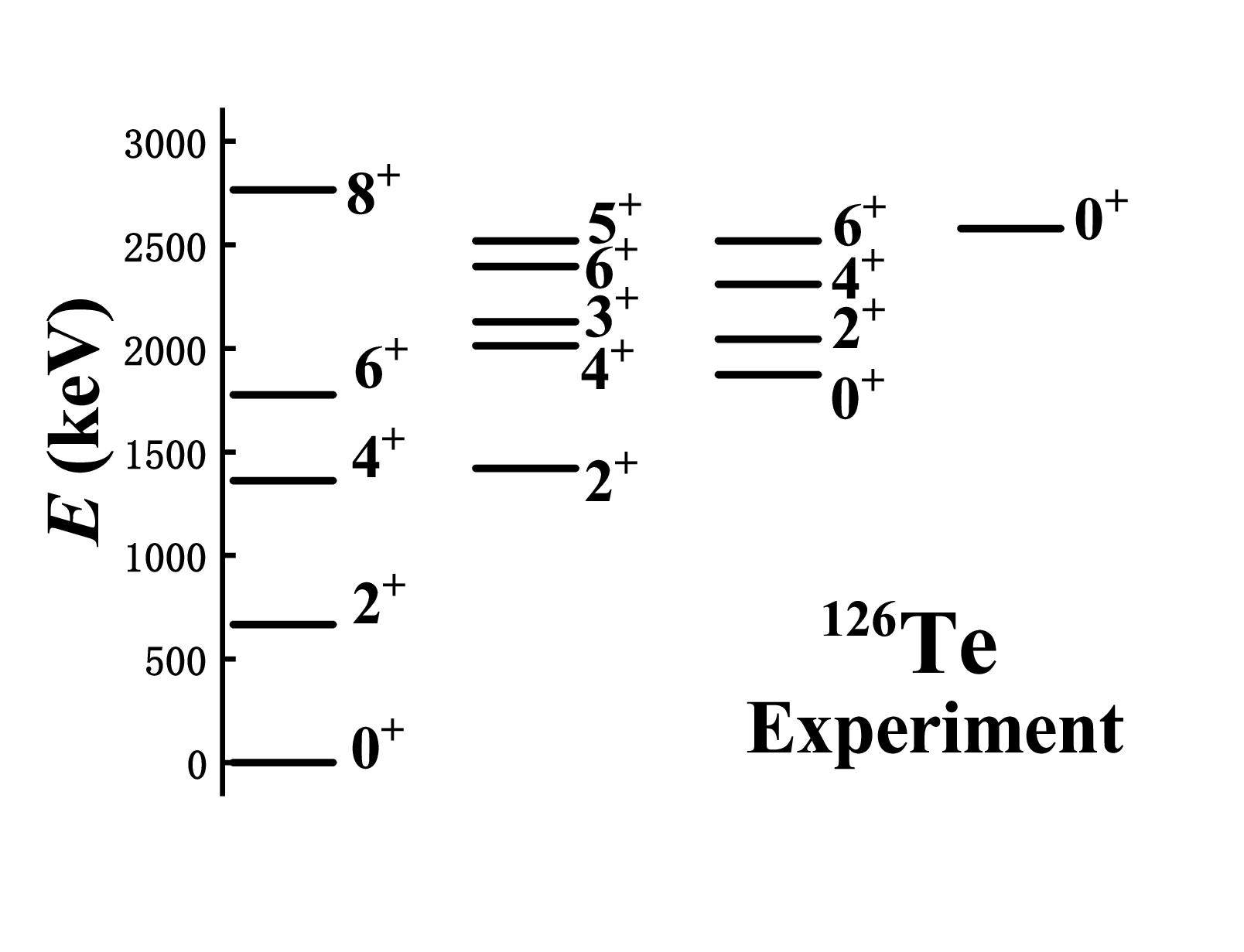}\\[-1mm]
\end{minipage}\hfill
\begin{minipage}[b]{.62\textwidth}
\centering
\TeGraphic{width=\textwidth}{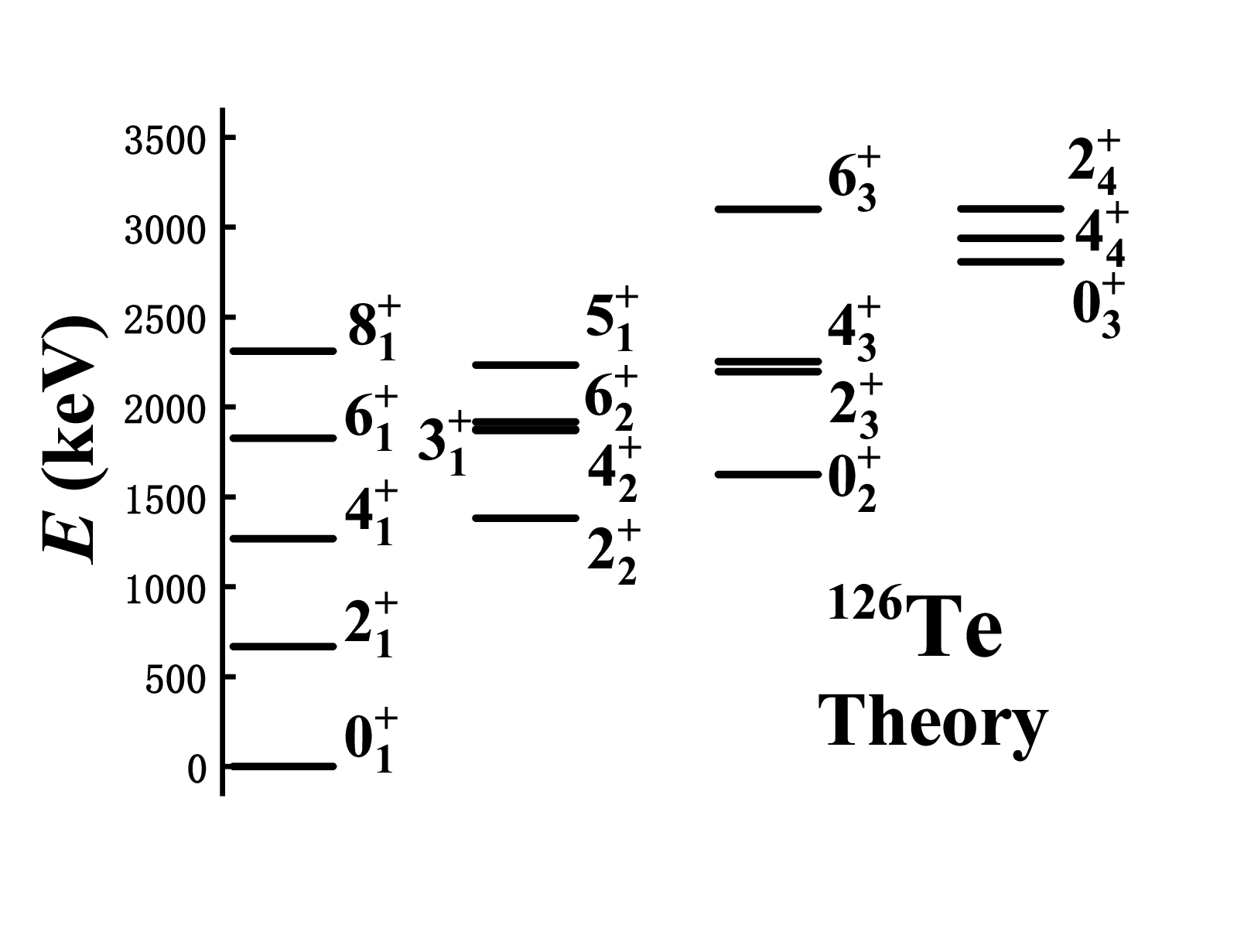}\\[-1mm]
\end{minipage}
\caption{Experimental (top) and calculated (bottom) level schemes of $^{126}$Te. Experimental data follow Ref. \cite{Te126}.}
\label{fig:te126}
\end{figure}

Figure~\ref{fig:te126} compares the experimental and calculated levels of $^{126}$Te. The calculation retains the regular sequence of $0^+_1$, $2^+_1$, $4^+_1$, $6^+_1$, and $8^+_1$ states. The groups containing the neighboring excited states remain alongside this sequence. In particular, the lower $2^+_2$, $4^+_2$, $3^+_1$, $6^+_2$, and $5^+_1$ levels display the same main order as in the experimental scheme.

The characteristic orders also continue from $^{124}$Te: the $4^+_2$ level is lower than the $3^+_1$ level, and the $6^+_2$ level is lower than the $5^+_1$ level. The calculation gives these relations as well as the main lower sequence. Thus the neighboring isotope tests the same structural features with a different boson number. The comparison of Figs.~\ref{fig:te124} and \ref{fig:te126} concerns this common arrangement and the continuation of the groups, together with the E2 results given below.

The excited $0^+$ states and the $2^+_3$, $4^+_3$, $6^+_3$, $2^+_4$, and $4^+_4$ states extend the comparison to higher energy. The related groups remain recognizable in the calculated scheme. As in $^{124}$Te, this comparison concerns the arrangement of the groups and their continuation with angular momentum. Both nuclei can therefore be considered within the same Hamiltonian, with the boson number and fitted coefficients appropriate to each isotope.

The E2 results are listed in Table~\ref{tab:e2te126}. The effective charge is determined from the experimental $2^+_1\rightarrow0^+_1$ value, and the calculated $4^+_1\rightarrow2^+_1$ strength is consistent with the experimental range. The $6^+_1\rightarrow4^+_1$ strength is smaller than both lower transitions and agrees closely with experiment. This is obtained with the same parameters that give the level scheme in Fig.~\ref{fig:te126}.

\begin{table}[htbp]
\caption{Experimental and calculated $B(E2)$ values for $^{126}$Te in W.u.}
\label{tab:e2te126}
\centering
\small
\renewcommand{\arraystretch}{1.17}
\begin{tabular*}{0.94\textwidth}{@{\extracolsep{\fill}}lcccc@{}}
\hline
Transition              & Experiment                & GCM        & PCM (PS1)        & Theory\\
\hline
$2^+_1\rightarrow0^+_1$ & $25.4(7)$                 & 27         & 26              & 25.1\\
$4^+_1\rightarrow2^+_1$ & $34^{+28}_{-28}$          & 30         & 34              & 32.9\\
$6^+_1\rightarrow4^+_1$ & $18.1(5)$                 & 36         & 21              & 17.4\\
$2^+_2\rightarrow2^+_1$ & $45^{+5}_{-4}$            & 13         & 30              & 39.5\\
$2^+_2\rightarrow0^+_1$ & $0.15^{+0.02}_{-0.01}$    & 0.13       & 0.26            & 0.65\\
$0^+_2\rightarrow2^+_1$ & $8.9(10)$                 & 13         & 10              & 20.8\\
$4^+_2\rightarrow4^+_1$ & $12^{+10}_{-9}$           & 7.6        & 7.8             & 20.2\\
$4^+_2\rightarrow2^+_1$ & $3.7(3)$                  & 0.18       & 0.92            & 0.09\\
$4^+_2\rightarrow2^+_2$ & $8.4(7)$                  & 18         & 11              & 15.1\\
$2^+_3\rightarrow2^+_2$ & $0.019^{+0.008}_{-0.001}$                & 3.1        & 0.21            & 1.37\\
$2^+_3\rightarrow2^+_1$ & $0.0010(1)$               & 0.17       & 1.6             & 0.08\\
$2^+_3\rightarrow0^+_1$ & $0.36(2)$                 & $<0.01$    & 0.40            & 0.02\\
$3^+_1\rightarrow2^+_2$ & $81(12)$                  & 29         & 9.7             & 38.7\\
$3^+_1\rightarrow4^+_1$ & $15^{+3}_{-2}$                   & 6.2        & 2.8             & 17.9\\
$3^+_1\rightarrow2^+_1$ & $0.55^{+0.08}_{-0.07}$    & 0.20       & 0.0066          & 1.1 \\
\hline
\end{tabular*}
\par\smallskip
\begin{minipage}{0.94\textwidth}
\footnotesize The experimental values and the GCM and PCM (PS1) calculations are from Ref.~\cite{2004Vanhoy}.
\end{minipage}
\end{table}

The small $B_{6/2}$ shows that the relative E2 strengths are described as well as their absolute scale. The $2^+_2\rightarrow2^+_1$ transition is also strong, whereas $2^+_2\rightarrow0^+_1$ remains much weaker. The principal relation between these two decays is thus retained in both isotopes. The transitions from the excited $0^+$ and $4^+$ states provide further comparisons of the calculated states and are considered together in the discussion.

For $^{126}$Te, a softer quadrupole potential was adopted by Vanhoy \textit{et al.} in the GCM to improve the energies of the low-spin multiplets \cite{2004Vanhoy}. In the particle-core model, two-proton excitations were coupled to phonons, and slightly more weight was placed on the particle configurations in PS1. The reduced $6^+_1\rightarrow4^+_1$ strength is better reproduced by PS1 than by the GCM, and the present SU3-IBM value is closer still to the measured strength (Table~\ref{tab:e2te126}). The weak $2^+_3\rightarrow2^+_1$ branch is overestimated by both of the earlier fits, even though the competing ground-state branch is well reproduced by PS1. The branching pattern thus provides a separate constraint on the particle-core coupling.

In the shell-model study of $^{124}$Te, Reece \textit{et al.} associated the suppression of the $6^+_1\rightarrow4^+_1$ strength with a substantial $\pi(0g_{7/2})^2$ component in the $6^+_1$ state \cite{Te124}. For $^{126}$Te, the measured $4^+_2\rightarrow2^+_1$ strength was reproduced by the ANTOINE calculation of Dey \textit{et al.} \cite{2024Dey} and is underestimated by the present calculation. The anomalous $6^+_1\rightarrow4^+_1$ decay was outside the E2 comparison in that shell-model study. A truncation favoring full occupancy of the neutron $h_{11/2}$ orbital improved the lowest yrast energies at the expense of the higher-spin energies, illustrating the sensitivity of the shell-model description to the configurations retained at each spin.

In the present SU3-IBM fits, the relative positions of the yrast and excited bands constrain the Hamiltonian alongside the E2 strengths. The $\hat n_d$ term mixes SU(3) representations split by the Casimir terms, and $\hat\Omega$ and $\hat\Lambda$ modify their spin-dependent level splittings. The E2 operator connects components within a common SU(3) representation, so a change in the shared components in the two wave functions can suppress the yrast decay at fixed effective charge. This provides a common mechanism for describing the reduced yrast strength in both isotopes within the same Hamiltonian form. In $^{126}$Te, the $3^+_1\rightarrow4^+_1$ strength is reproduced within its experimental uncertainty, while the weak $2^+_3\rightarrow2^+_2$ branch is still overestimated (Table~\ref{tab:e2te126}).

The $^{126}$Te result extends the description of the anomaly from the $N=6$ calculation to $N=5$. The change in boson number is accompanied by different SU(3) interaction coefficients, while the E2 operator keeps the same form. The irregular sequence of levels and the unusually weak $6^+_1\rightarrow4^+_1$ transition coexist in the calculated spectrum. This is the feature that the fits of both nuclei are intended to describe.

\section{The quadrupole moment of the $2_{1}^{+}$ state}

\begin{figure}[htbp]
\centering
\TeGraphic{width=.62\textwidth}{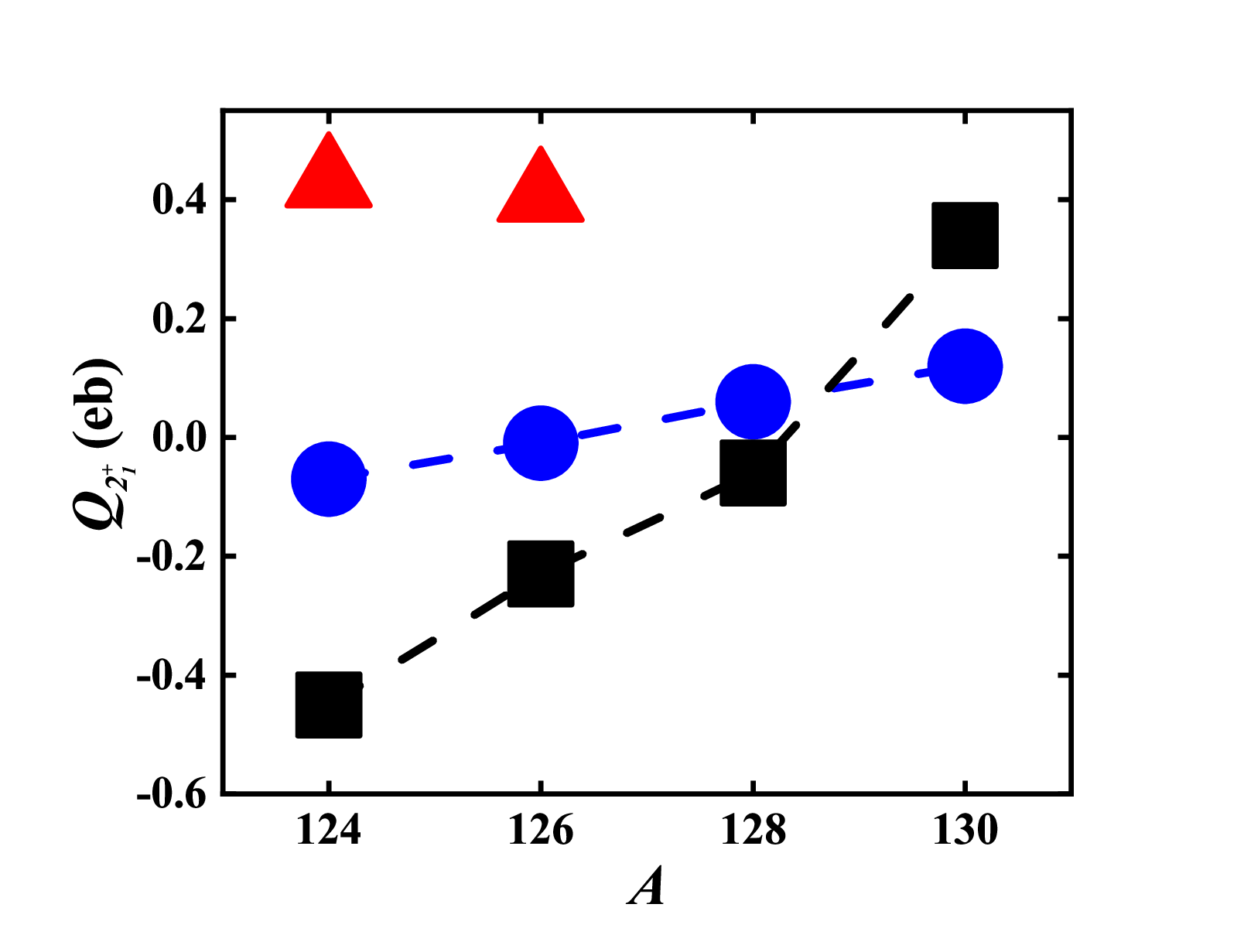}
\caption{Spectroscopic quadrupole moments $Q(2^+_1)$ in $^{124-130}$Te. Black squares show the experimental values for $^{124,126}$Te from Refs.~\cite{Te126,2008Katakura,2016Stone}, for $^{128}$Te from Ref.~\cite{1978Bechara}, and for $^{130}$Te from Ref.~\cite{2026Sensharma}. Blue circles show the large-scale shell-model results from Fig.~5(c) of Ref.~\cite{2026Sensharma}. Red triangles show the present SU3-IBM results.}
\label{fig:q}
\end{figure}

The electric quadrupole moments give a separate comparison. Figure~\ref{fig:q} shows the experimental evolution in $^{124-130}$Te \cite{Te126,2008Katakura,1978Bechara,2026Sensharma}. The experimental $Q(2^+_1)$ values in $^{124,126}$Te are negative, whereas the fitted parameters give positive values. The quadrupole moments change appreciably around $^{126}$Te, approach zero at $^{128}$Te, and become positive at $^{130}$Te. In the usual interpretation of the signs, this trend is consistent with a change from the prolate to the oblate shapes \cite{Wang23}. The recent $^{130}$Te measurement supports weak oblate deformation \cite{2026Sensharma}.  

Further adjustment of the interactions should include the $Q(2^+_1)$ value together with the level arrangements and the E2 transition strengths. Additional configuration mixing and a larger model space should be examined, which can be expected for $^{124,126}$Te \cite{Wang251}.

\section{Conclusion}

In this paper, the $B(E2;6^+_1\rightarrow4^+_1)$ anomaly in $^{124,126}$Te is studied with the SU3-IBM. The Hamiltonian contains the spherical term and the SU(3) higher-order interactions used in the earlier studies of the Cd and Pd nuclei. The relative positions of the levels and the overall shapes of the level schemes are compared with the experimental data. The calculation retains the main level organization of both nuclei and gives a better structural comparison for $^{124}$Te.

With the effective charge fixed by the $2^+_1\rightarrow0^+_1$ B(E2) value, the $6^+_1\rightarrow4^+_1$ transition strength is reduced below the lower transitions in each nucleus. The anomalous strength is particularly well described in $^{126}$Te. The strong and weak decays from the $2^+_2$ state provide an additional comparison using the same calculated states. These results show that the SU(3) higher-order interactions can describe the anomalous E2 relation together with the special experimental level structure, and support extending this application of the SU3-IBM from the Cd, Pd regions to the neighboring Te nuclei.

% Bibliography typesetting modeled on the supplied journal example.
\begingroup
\linespread{1}\selectfont
\IfFileExists{ot1ptm.fd}{\fontfamily{ptm}\selectfont}{}
\definecolor{TeReferenceBlue}{RGB}{0,114,154}
\newcommand{\TeReferenceLink}[2]{\href{#1}{\textcolor{TeReferenceBlue}{#2}}}

\endgroup
\end{document}